\documentclass[letterpaper]{article} 
\PassOptionsToPackage{table}{xcolor}
\usepackage{aaai2027}  
\usepackage[hyphens]{url}  
\usepackage{graphicx} 
\usepackage{natbib}  
\usepackage{caption} 
\usepackage{algorithm}
\usepackage{algorithmic}

\usepackage{newfloat}
\usepackage{listings}
\DeclareCaptionStyle{ruled}{labelfont=normalfont,labelsep=colon,strut=off} 
\floatstyle{ruled}
\newfloat{listing}{tb}{lst}{}
\floatname{listing}{Listing}

\usepackage{booktabs}

\usepackage{soul}
\usepackage{xspace}
\usepackage{amsmath,amssymb,amsfonts}

\usepackage{amsthm}
\usepackage{tabularx}
\usepackage{array}
\usepackage{subfigure}
\usepackage{color}

\definecolor{WinGreen}{HTML}{007000} 
\definecolor{LoseRed}{HTML}{A04040} 
\definecolor{IgnoreGray}{HTML}{666666} 
\newcolumntype{C}{>{\centering\arraybackslash}X}

\newcommand{\eg}{\emph{e.g., }}

\newcommand{\aka}{\emph{a.k.a. }}

\newtheorem{lemma}{Lemma}
\newtheorem{remark}{Remark}

\title{TopoSID: Topological Pairwise Alignment for Semantic ID in Generative Recommendation}
\newcommand{\ours}{TopoSID\xspace} 
\author {
    Sirui Chen\textsuperscript{\rm 1,\rm 3,\rm 4}\equalcontrib,
    Yi Xu\textsuperscript{\rm 2}\equalcontrib,
    Hao Deng\textsuperscript{\rm 2},
    Yuan Gao\textsuperscript{\rm 2},
    Yu Zhang\textsuperscript{\rm 2},
    Xiaoyi Zeng\textsuperscript{\rm 2},
    Jinxin Hu\textsuperscript{\rm 2}\corresponding,
    Can Wang\textsuperscript{\rm 1,\rm 3,\rm 5},
    Jiawei Chen\textsuperscript{\rm 1,\rm 3,\rm 4,\rm 5}\corresponding
}
\affiliations {
    \textsuperscript{\rm 1}Zhejiang University, Hangzhou, China\\
    \textsuperscript{\rm 2}Alibaba Group, Beijing, China\\
    \textsuperscript{\rm 3}State Key Laboratory of Blockchain and Data Security, Zhejiang University, Hangzhou, China\\
    \textsuperscript{\rm 4}College of Computer Science and Technology, Zhejiang University, Hangzhou, China\\
    \textsuperscript{\rm 5}Hangzhou High-Tech Zone (Binjiang) Institute of Blockchain and Data Security, Hangzhou, China\\
    chenthree@zju.edu.cn,
    xy397404@alibaba-inc.com,
    denghao.deng@alibaba-inc.com,
    jianbei.gy@alibaba-inc.com,
    daoji@alibaba-inc.com,
    yuanhan@taobao.com,
    jinxin.hjx@alibaba-inc.com,
    wcan@zju.edu.cn,    
    sleepyhunt@zju.edu.cn
}

\begin{document}

\maketitle

\begin{abstract}
Generative recommendation (GR) assigns each item a discrete Semantic ID (SID) via vector quantization and autoregressively predicts user preferences. However, existing quantization methods optimize purely pointwise reconstruction objectives, entirely ignoring the pairwise relational topology between items that is fundamental to recommendation quality.
We propose \textbf{TopoSID}, a topological pairwise alignment framework for SID construction that explicitly injects inter-item relational structure into the discrete token space.
TopoSID constructs an interaction graph and an attribute graph to capture collaborative and attribute-based item relationships, and defines a parameter-free multi-order topological similarity score that captures structural information theoretically equivalent to GCN propagation, yet avoids the optimization conflicts and scalability bottlenecks of jointly training a graph network. This score is then used as pairwise alignment objectives, supervising SID similarities to reflect high-order graph topology.
Extensive experiments demonstrate that TopoSID generally improves recommendation quality across multiple tokenizer backbones, and an online A/B test on an advertising platform confirms significant gains in revenue (+1.77\%), ROI (+2.90\%), and GMV (+4.64\%) with zero additional inference latency.
\end{abstract}

\begin{links}
    \link{Code}{https://github.com/StupidThree/TopoSID}
    \link{Extended version}{http://arxiv.org/abs/2612.20909}
\end{links}

\section{Introduction}

\begin{figure}[t]
\centering
\includegraphics[width=\linewidth]{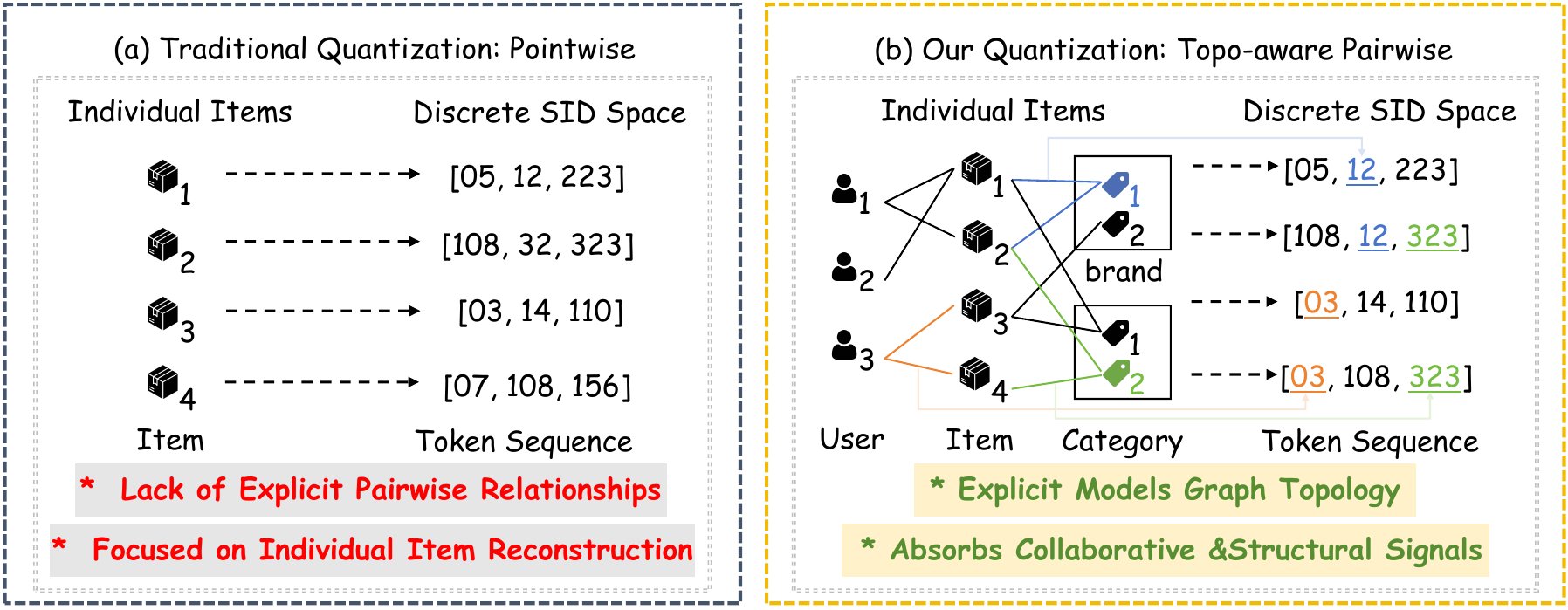}
\caption{Comparison between traditional pointwise quantization and our topo-aware quantization for SID generation.
}
\label{fig: intro}
\end{figure}

Traditional recommendation systems rely on collaborative or content-based matching~\cite{aljunid2025collaborative, roy2022systematic, hasan2025based, raza2024comprehensive} to retrieve relevant items from vast catalogs~\cite{guo2019streaming}. Recently, the remarkable success of large language models has inspired a generative recommendation (GR) paradigm~\cite{rajput2023recommender, hou2023learning, wang2024learnable, deng2025onerec}: instead of scoring items directly, GR assigns each item a discrete token sequence (\aka Semantic ID or SID) and autoregressively predicts the next item's SID.
Because SIDs serve as direct supervision targets, the relational structure encoded within them dictates what the generative model can learn.
In GR, SIDs are typically constructed by quantizing pretrained item embeddings into a tuple of discrete codes using Residual-Quantized VAE (RQ-VAE)~\cite{lee2022autoregressive} or similar vector quantization methods~\cite{chen2025onesearch, zhang2025gpr}, which optimize the reconstruction of individual embeddings through a learnable codebook in an isolated manner, as shown in Figure~\ref{fig: intro}.

However, a critical limitation of this reconstruction-based framework is its neglect of the pairwise relational topology between items. Existing methods optimize purely pointwise objectives, where each item's embedding is encoded and reconstructed independently, with no supervision on how items relate to others in the SID space.
Yet pairwise relational topology between items is widely regarded as the cornerstone of recommendation: items interacted with by the same user tend to share similar attributes, and users tend to interact with items that are similar to those they have previously engaged with~\cite{sarwar2001item, rendle2009bpr, hu2008collaborative, rendle2014improving}.
Recent work highlights two signals that are naturally available for capturing item pairwise relations:
\textbf{Collaborative signals} capture co-interaction patterns derived from user histories, where items frequently consumed together reflect similar user preferences and should be placed close to each other in the discrete space.
\textbf{Expert-defined structural attribute signals} represent the inherent metadata hierarchies (\eg category trees and seller attributes), where items sharing common attribute values exhibit close semantic proximity.

Some recent efforts have been made to utilize these relational signals, but they face significant limitations:
1)~Most methods fuse collaborative or structural information as additional modalities via representation alignment~\cite{wang2024learnable} or parallel token generation~\cite{liu2024mmgrec, xu2025mmq}. These approaches compress relational data into dense embeddings before tokenization, absorbing relational signals implicitly through pointwise objectives without explicitly modeling the pairwise structures.
2)~A few works introduce explicit pairwise supervision, such as binary classification for co-occurring items~\cite{lepage2025closing} or contrastive learning for shared categories~\cite{liu2025cat}. While imposing pairwise constraints, these relational signals are binary and first-order, failing to capture the graded, higher-order relational structure.
High-order relations, which reflect how items are transitively connected through chains of shared users or attributes across multiple hops, are known to carry substantially richer collaborative and content signals~\cite{wang2019neural, tran2026graph, zheng2025modeling, xue2019deep, chen2024sigformer} and are essential for modeling the comprehensive relevance of items in SID space.

To address these limitations, we propose \textbf{\ours}, a \textbf{Topo}logical pairwise alignment framework for \textbf{S}emantic \textbf{ID} construction. We formulate an interaction graph and an attribute graph to naturally capture high-order relationships from both collaborative and attribute perspectives.
To inject these multi-hop dependencies into the SID space, we define a multi-order topological similarity score based on the overlap of multi-hop walk endpoints, which is theoretically grounded in GCN-propagated feature similarity.
Crucially, while this score is theoretically equivalent in expectation to GCN-propagated structural similarity, it is computed directly without learnable parameters. This avoids the optimization conflicts of jointly training a GCN alongside a parameter-heavy tokenizer. We incorporate this score as an explicit pairwise alignment objective, directly supervising SID similarities to reflect the underlying graph topologies.

Our main contributions are as follows:
\begin{itemize}
\item We identify the lack of pairwise relational supervision in existing SID construction, and propose \ours to address it via multi-order topological alignment from interaction and attribute graphs.
\item We define a multi-order topological similarity score via multi-hop neighborhood overlap, theoretically equivalent to GCN propagation yet computed without any trainable parameters, avoiding optimization conflicts and scaling efficiently to large catalogs.
\item Extensive offline experiments and an online A/B test on an advertising platform demonstrate consistent performance gains with \textbf{advertising revenue (+1.77\%)}, \textbf{ROI (+2.90\%)}, and \textbf{GMV (+4.64\%)}, confirming the effectiveness and industrial applicability of \ours.
\end{itemize}
\section{Preliminaries}

\subsection{Problem Formulation.}
Let $\mathcal{U}$ and $\mathcal{I}$ denote the sets of users and items, respectively. For each user $u \in \mathcal{U}$, we observe a chronologically ordered interaction sequence $S_u = (i_1, i_2, \dots, i_T)$, where $i_t \in \mathcal{I}$ is the $t$-th item interacted with by $u$. The goal of sequential recommendation is to predict the next item $i_{T+1}$ that $u$ is most likely to interact with.

Each item $i \in \mathcal{I}$ is associated with a set of attributes. Let $\mathcal{A}$ denote the collection of attribute types.
For each attribute $X \in \mathcal{A}$, let $\mathcal{A}_X$ denote its discrete value set. Item $i$ takes value $a_{i,X} \in \mathcal{A}_X$ for attribute $X$, and its full attribute profile is $A_i = \{$ $a_{i,X}| X \in \mathcal{A}\}$.

\subsection{Generative Recommendation}

Generative recommendation approaches decompose the problem into two stages: item tokenization and autoregressive generation:
1)~In the first stage, each item $i \in \mathcal{I}$ is assigned a discrete token sequence $\mathbf{c}_i = [c_i^{(1)}, c_i^{(2)}, \dots, c_i^{(L)}]$, called its Semantic ID (SID), which compactly encodes item semantics into a small vocabulary of discrete codes.
2)~In the second stage, an autoregressive model is trained on user interaction sequences represented by their SIDs, and predicts the SID of the next item token-by-token.

The quality of item tokenization directly determines the semantic structure that the autoregressive model must learn; items with similar SIDs tend to receive similar recommendations. Therefore, the tokenization stage is critical to overall recommendation performance.

\subsection{RQ-VAE Tokenization}
RQ-VAE~\cite{lee2022autoregressive} is the most commonly used method for item tokenization in generative recommendation. Given a pretrained embedding $\mathbf{x}_i \in \mathbb{R}^{d_{\mathbf x}}$ for item $i$, the tokenization proceeds as follows:

\subsubsection{Encoding.}
A learnable encoder projects the semantic embedding into
\begin{equation}
\mathbf{z}_i = \mathrm{Encoder}(\mathbf{x}_i)  \in \mathbb R^{d_{\mathbf z}}
\end{equation}

\subsubsection{Residual Quantization.}
$\mathbf{z}_i$ is quantized by $L$ successive codebook layers, where the $l$-th codebook is $\mathbf E^{(l)}=\{{\mathbf{e}_k^{(l)}} \in \mathbb R^{d_{\mathbf z}}\}$.
With the initial residual $\mathbf{r}_i^{(0)} = \mathbf{z}_i$, the $l$-th token is assigned via
\begin{equation}
c_i^{(l)} = \arg\min_k \left\|\mathbf{r}_i^{(l-1)} - \mathbf{e}_k^{(l)}\right\|
\end{equation}
and the residual is updated as
\begin{equation}
\mathbf{r}_i^{(l)} = \mathbf{r}_i^{(l-1)} - \mathbf{e}_{c_i^{(l)}}^{(l)}
\end{equation}

\subsubsection{Decoding.}
The quantized embedding $\hat{\mathbf{z}}_i = \sum_{l=1}^{L} \mathbf{e}_{c_i^{(l)}}^{(l)} \in \mathbb R^{d_{\mathbf z}}$ is decoded back to
\begin{equation}
\hat{\mathbf{x}}_i = \mathrm{Decoder}(\hat{\mathbf{z}}_i) \in \mathbb R^{d_{\mathbf x}}
\end{equation}

\subsubsection{Training Objective.}
The encoder, decoder, and codebook entries are jointly optimized by minimizing:
\begin{equation}
\mathcal{L}_{\text{quant}} = \mathcal{L}_{\text{recon}} + \gamma   \mathcal{L}_{\text{commit}}
\label{eq: standard RQ-VAE loss}
\end{equation}
The reconstruction loss and commitment loss are defined as
\begin{align}
& \mathcal{L}_{\text{recon}} = \sum_{i \in \mathcal{I}} \left\|\mathbf{x}_i - \hat{\mathbf{x}}_i\right\|^2 \\
& \mathcal{L}_{\text{commit}} = \sum_{i \in \mathcal{I}} \sum_{l=1}^{L} \left[ \left\|\mathrm{sg}[\mathbf{r}_i^{(l-1)}] - \mathbf{e}_{c_i^{(l)}}^{(l)}\right\|^2 \right. \nonumber \\
& \hphantom{\mathcal{L}_{\text{commit}} = \sum_{i \in \mathcal{I}} \sum_{l=1}^{L}}\left.\hphantom{\left[\vphantom{\left\|\mathrm{sg}[\mathbf{r}_i^{(l-1)}] - \mathbf{e}_{c_i^{(l)}}^{(l)}\right\|^2}\right.}\mathord{+}\; \left\|\mathbf{r}_i^{(l-1)} - \mathrm{sg}[\mathbf{e}_{c_i^{(l)}}^{(l)}]\right\|^2 \right]
\end{align}
where $\mathrm{sg}[\cdot]$ denotes the stop-gradient operator.
\begin{figure*}[t]
    \centering
    \includegraphics[width=\linewidth]{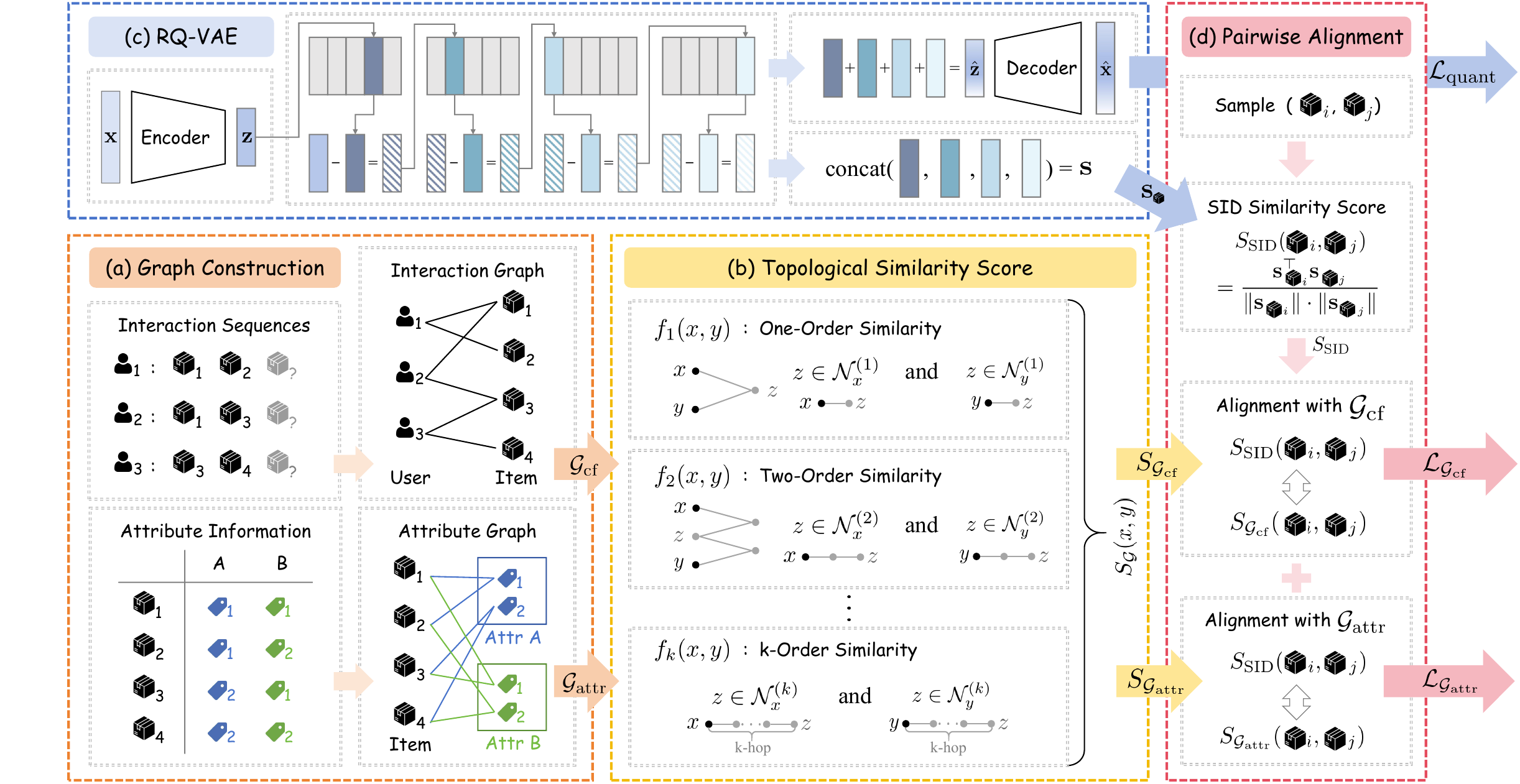}
    \caption{Overall framework of \ours.
    (a)~User interaction sequences and item attribute information are used to construct an interaction graph $\mathcal{G}_{\text{cf}}$ and an attribute graph $\mathcal{G}_{\text{attr}}$.
    (b)~High-order topological similarity scores $S_{\mathcal{G}_{\text{cf}}}$ and $S_{\mathcal{G}_{\text{attr}}}$ are computed from the two graphs via multi-hop neighborhood overlap.
    (c)~RQ-VAE encodes each item into a discrete SID and produces a codebook-based representation $\mathbf{s}$.
    (d)~Pairwise align $S_{\text{SID}}(i,j)$ with both topological similarity scores, yielding alignment losses $\mathcal{L}_{\mathcal G_{\text{cf}}}$ and $\mathcal{L}_{\mathcal G_{\text{attr}}}$ that are combined with the RQ-VAE quantization loss $\mathcal{L}_{\text{quant}}$ to form the final training objective.
    }
    \label{fig: method}
\end{figure*}

\section{Methodology}

In this section, we introduce TopoSID, a novel tokenization framework that explicitly aligns the SID space with high-order topological structures from graphs in recommendation.

\subsection{Overview of \ours}

The core insight of \ours is that item tokenization should preserve pairwise relational structures, rather than merely minimizing per-item reconstruction errors. As illustrated in Figure~\ref{fig: method}, \ours augments the standard RQ-VAE with two auxiliary alignment losses through three steps: 1)~constructing an interaction graph and an attribute graph to capture collaborative and attribute-based item relations;
2)~defining a parameter-free topological similarity score that is equivalent to GCN propagation; and 3)~training the tokenizer with pairwise alignment objectives that match SID similarities to these graph-derived scores.

\subsection{Graph Construction}

We build two undirected bipartite graphs to encode complementary sources of item relations, as shown in Figure~\ref{fig: method}(a).

1)~Interaction Graph:
The interaction graph $\mathcal{G}_{\text{cf}} = (\mathcal{V}_{\text{cf}}, \mathcal{E}_{\text{cf}})$ is a bipartite graph over users and items. The vertex set is
$
\mathcal{V}_{\text{cf}} = \mathcal{U} \cup \mathcal{I}
$,
and the edge set
$
\mathcal{E}_{\text{cf}} = \{(u, i) \mid u \in \mathcal{U},\ i \in S_u\}
$
links users to their interacted items.
Items sharing common users are naturally connected through short paths, effectively capturing collaborative filtering signals.

2)~Attribute Graph:
The attribute graph $\mathcal{G}_{\text{attr}} = (\mathcal{V}_{\text{attr}}, \mathcal{E}_{\text{attr}})$ is a bipartite graph over items and attribute values. The vertex set is
$
\mathcal{V}_{\text{attr}} = \mathcal{I} \cup \bigcup_{X \in \mathcal{A}} \mathcal{A}_X
$,
and the edge set
$
\mathcal{E}_{\text{attr}} = \{(i, x)\mid i \in \mathcal{I},\ x \in A_i\}
$
connects item $i$ to each of its attribute values. Here, items sharing attribute values are linked via two-hop paths, with higher-order paths revealing more nuanced semantic correlations.

For a constructed graph $\mathcal{G} = \{\mathcal{V}, \mathcal{E}\}$, we denote the first-order neighborhood $\mathcal{N}_x^{(1)}$ as the set of nodes directly connected to $x$. To capture structural connectivity, we define the $k$-th order neighborhood $\mathcal{N}_x^{(k)}$ as the multiset of endpoints of all $k$-hop walks originating from $x$:
\begin{equation}
\mathcal{N}_x^{(k)} =
\begin{cases}
\{y \mid \langle x, y\rangle \in \mathcal{E}\}  & k=1 \\
\biguplus_{y \in \mathcal{N}_x^{(k-1)}} \mathcal{N}_y^{(1)} & k > 1
\end{cases}
\end{equation}
where $\biguplus$ denotes multiset union. A node $y$ appears in $\mathcal{N}_x^{(k)}$ with a multiplicity equal to the number of distinct $k$-hop walks from $x$ to $y$. Higher multiplicity intrinsically indicates stronger structural connectivity between the nodes.

\subsection{Topological Similarity Score}

To inject pairwise structure into SID space, we need to capture the item relations encoded in $\mathcal{G}_{\text{cf}}$ and $\mathcal{G}_{\text{attr}}$.
Graph Convolutional Networks (GCNs) are known to propagate such structural information through multi-hop aggregation. %
Here, we use a topological similarity score capturing the same relational signal as GCN propagation, but computed directly from graph structure without instantiating a trainable model.

\subsubsection{Definition.}
Given a graph $\mathcal{G}$, we define the similarity between nodes $x$ and $y$ as a weighted combination of $k$-th order topological similarities:
\begin{equation}
S_{\mathcal G}(x, y) = \alpha_0 +\sum_{k=1}^{K} \alpha_k f_k(x, y)
\label{eq:definition_S_G}
\end{equation}
where $\alpha_k \geq 0$ are hyperparameters,
and the $k$-th order topological similarity $f_k(x,y)$ measures the normalized overlap of $k$-hop walk endpoints shared by $x$ and $y$:
\begin{equation}
f_k(x,y) = \frac{\displaystyle\sum_{u\in\mathcal{N}_x^{(k)}}\sum_{v\in\mathcal{N}_y^{(k)}} \mathbb{I}_{\{u=v\}}}{|\mathcal{N}_x^{(k)}|\,|\mathcal{N}_y^{(k)}|}
\label{eq:definition_f}
\end{equation}
where $\mathbb{I}_{\{u=v\}}$ is the indicator function and $|\cdot|$ denotes multiset cardinality. The numerator counts pairs of $k$-hop walks from $x$ and $y$ that share the same endpoint, while the denominator counts all possible walk pairs. Thus, $f_k(x,y)$ represents the probability that two independently and uniformly sampled $k$-hop walks from $x$ and $y$ terminate at the same node.

\subsubsection{Theoretical Grounding.}
The multiset walk-counting in $S_{\mathcal{G}}$ precisely mirrors GCN aggregation.
We formalize this connection in Lemma~\ref{lemma1} (proof in Appendix~A of the extended version):

\begin{lemma} \label{lemma1}
Consider a virtual multi-layer GCN constructed for theoretical analysis, where each dimension of initial node features is drawn i.i.d.\ from $\mathcal{N}(\mu, \sigma^2)$.
Let $\mathbf{h}_v^{(k)} \in \mathbb{R}^{d_{\mathbf{h}}}$ denote the feature representation of node $v \in \mathcal{V}$ at the $k$-th layer.
With mean-pooling aggregation on graph $\mathcal{G}$, $S_{\mathcal G}(x, y)$ can be written as:
\begin{equation}
S_{\mathcal G}(x, y) = \beta_0 + \sum_{k=1}^{K} \beta_k \mathbb{E}\!\left[(\mathbf{h}_x^{(k)})^\top \mathbf{h}_y^{(k)}\right]
\end{equation}
where $\beta_0, \beta_1, \dots, \beta_K$ are constants determined by $\alpha_0, \alpha_1, \dots, \alpha_K$, $d_{\mathbf{h}}$, $\mu$, and $\sigma^2$.
\end{lemma}

\begin{remark}[Structural Interpretation]\label{remark1}
Lemma 1 establishes that $S_G(x,y)$ equals the expected inner product of node representations produced by a GCN that propagates purely structural information, with no learned parameters and no task-specific supervision. This equivalence confirms that $S_G$ captures precisely the relational signal that graph convolution encodes from topology alone, without inheriting any bias from pre-trained item features.
\end{remark}

\begin{remark}[Practical Advantages]\label{remark2}
Despite this theoretical equivalence, we compute $S_{\mathcal{G}}$ directly for two practical reasons:
1)~\textbf{Optimization stability:} Jointly training a GCN alongside a parameter-heavy RQ-VAE often leads to optimization conflicts and interferes with the quantization objective.
2)~\textbf{Industrial scalability:} Direct computation allows $S_{\mathcal{G}}(x,y)$ to be evaluated on-demand for sampled pairs. This avoids the costly full-graph forward passes required by GCNs, enabling efficient scaling to massive item catalogs.
\end{remark}

\subsubsection{Decoupling Similarity Across Orders.}
Pairs of $(k{-}1)$-hop walks with a common endpoint can follow the same edge to contribute again to $f_k(x,y)$ in Eq.\eqref{eq:definition_f}. To reduce this redundancy, we construct the pure $k$-th order neighborhood multiset $\mathcal{M}_{x,y}^{(k)}$ by expanding the occurrences that remain after multiset subtraction:
\begin{equation}
\mathcal{M}_{x,y}^{(k)} = \biguplus_{z \in (\mathcal{N}_{x}^{(k-1)} \setminus \mathcal{N}_{y}^{(k-1)})} \mathcal{N}_{z}^{(1)}, \quad \text{for } k > 1
\end{equation}
where $\setminus$ denotes multiset difference, and $\mathcal{M}_{x,y}^{(1)} = \mathcal{N}_x^{(1)}$. We then obtain the pure-order similarity $\tilde{f}_k(x, y)$ by substituting $\mathcal{N}$ with $\mathcal{M}$ in Eq.\eqref{eq:definition_f}, and substituting $\tilde{f}_k(x, y)$ for $f_k(x, y)$ in Eq.\eqref{eq:definition_S_G} yields final topological similarity score $\tilde{S}_{\mathcal{G}}(x,y)$. Detailed formulations are provided in Appendix~B.

\subsection{Pairwise Alignment Training Objective} \label{sec:method_train}

Given an item $i$, its SID $\mathbf{c}_i = [c_i^{(1)}, \dots, c_i^{(L)}]$ selects codebook entries from each quantization layer. We represent the SID of item $i$ by concatenating its selected codebook embeddings:
\begin{equation}
\mathbf{s}_i = \mathbf{e}_{c_i^{(1)}}^{(1)} \oplus \mathbf{e}_{c_i^{(2)}}^{(2)} \oplus \cdots \oplus \mathbf{e}_{c_i^{(L)}}^{(L)} \in \mathbb{R}^{L d_{\mathbf z}}
\end{equation}
where $\oplus$ denotes vector concatenation and $d_{\mathbf z}$ is the codebook embedding dimension. The pairwise similarity score between items $i$ and $j$ in SID space is then defined as their cosine similarity:
\begin{equation}
S_{\text{SID}}(i, j) = \frac{\mathbf{s}_i^\top \mathbf{s}_j}{\|\mathbf{s}_i\| \|\mathbf{s}_j\|}
\label{eq: S_SID}
\end{equation}

We align the SID similarity $S_{\text{SID}}(i,j)$ to the graph-derived similarity $\tilde{S}_{\mathcal G}(i,j)$ via a margin-based regression loss. For a mini-batch $\mathcal{B}$ of sampled item pairs $(i,j)$, the alignment loss for a given graph is:
\begin{equation}
\label{eq:graph-alignment}
\mathcal{L}_{\mathcal G} = \frac{1}{|\mathcal{B}|} \sum_{(i,j) \in \mathcal{B}} \left[\max\!\left(0,\ \left|\tilde{S}_{\mathcal G}(i, j) - S_{\text{SID}}(i, j)\right| - \epsilon\right)\right]^2
\end{equation}
where $\epsilon \geq 0$ is a tolerance margin that prevents over-fitting to noisy similarity estimates. %

The complete training objective combines the standard RQ-VAE loss with the two graph alignment losses:
\begin{equation}
\mathcal{L} = \mathcal{L}_{\text{quant}} + \lambda_{\text{cf}}  \mathcal{L}_{\mathcal G_{\text{cf}}} + \lambda_{\text{attr}}  \mathcal{L}_{\mathcal G_{\text{attr}}}
\end{equation}
where $\mathcal{L}_{\text{quant}}$ is the standard RQ-VAE objective defined in Eq.\eqref{eq: standard RQ-VAE loss}. $\mathcal{L}_{\mathcal G_{\text{cf}}}$ and $\mathcal{L}_{\mathcal G_{\text{attr}}}$ are the alignment losses computed using graph $\mathcal G_{\text{cf}}$ and $\mathcal G_{\text{attr}}$, respectively. The hyperparameters $\lambda_{\text{cf}}$ and $\lambda_{\text{attr}}$ control the relative contribution of each alignment signal.
By jointly optimizing these objectives, the tokenizer accomplishes quantization tasks while maintaining the topological relationships in collaborative and attribute spaces.

To ensure efficiency, we build the graphs offline and compute topological similarity only for within-batch item pairs during training. Mini-batches are organized by user ID to increase informative pair density and reduce the dominance of near-zero-similarity pairs. Details are given in Appendix~E.

\subsection{Comparison with Existing Methods}
\label{sec:method_comparison}
We compare \ours with two primary paradigms that model item relations in SID:

1) \textbf{Compared with pointwise alignment:} Unlike LETTER~\cite{wang2024learnable} and DAS~\cite{ye2025dual} that independently align each item's SID to modality embeddings, \ours imposes explicit \textit{pairwise} constraints to capture relational dependencies often ignored by per-item matching.

2) \textbf{Compared with binary first-order pairwise supervision:} While COSETTE~\cite{lepage2025closing} and CAT-ID$^2$~\cite{liu2025cat} use binary labels (e.g., co-occurrence), they discard the \textit{graded, multi-hop} relational structure.
\ours supervises SID similarity with continuous, high-order topological scores from both interaction and attribute graphs. This captures multi-scale neighborhood overlaps without extra trainable parameters, ensuring plug-and-play compatibility with any tokenizer backbone.
\section{Experiments}

In this section, we conduct experiments to answer five research questions:
\begin{itemize}
\item \textbf{RQ1:} How does \ours perform compared with existing methods?
\item \textbf{RQ2:} How do \ours components contribute?
\item \textbf{RQ3:} How does topology order $K$ affect performance?
\item \textbf{RQ4:} Does \ours explicitly align SIDs with semantic relationships?
\item \textbf{RQ5:} Can \ours deliver improvements in real-world online platforms?
\end{itemize}

\subsection{Offline Experimental Settings}

\subsubsection{Datasets.}
We evaluate on two datasets:
\textbf{Amazon-M2}~\cite{jin2023amazon}, a public multimodal dataset widely used in recommendation methods \cite{bao2023bi,harte2023leveraging};
and an \textbf{industrial dataset} from Alibaba's advertising platform collected from October 2025 to March 2026.
Dataset statistics are shown in Table \ref{tab:dataset_stats}, and other information is detailed in Appendix~C.

\begin{table}[t]
\centering
{
\setlength{\tabcolsep}{1mm}
\small
\begin{tabular}{ccccc}
\toprule
{Dataset} & {\#Users} & {\#Items} & {\#Interactions} & {Avg. Length} \\
\midrule
Amazon-M2  & 2.1M  & 1.4M  & 16.8M & 4.2 \\
Industrial Dataset & 35.1M & 48.1M & 5.7B  & 162 \\
\bottomrule
\end{tabular}%
}
\caption{The statistics of datasets. ``Avg. Length'' denotes the average number of user-item interactions per user.}
\label{tab:dataset_stats}
\end{table}

\subsubsection{Metrics.}
We use two groups of metrics: 1) We evaluate recommendation accuracy via \textit{Recall@K} and \textit{NDCG@K} at $K \in \{5, 10\}$ as previous work~\cite{xing2025reg4rec,xu2025mmq}; 2) We assess tokenization quality via reconstruction loss ($\mathcal{L}_{\text{recon}}$), token entropy, and codebook utilization.

\subsubsection{Baselines.}
We compare against four RQ-VAE augmentation methods (CoST, LETTER, COSETTE, CAT-ID$^2$) and four tokenizer backbones (RQ-VAE, OPQ, MMQ, PSRQ). Detailed descriptions are in Appendix~D.

\subsubsection{Implementation.}
We employ REG4REC~\cite{xing2025reg4rec} as our unified generative backbone. Detailed parameter settings are provided in Appendix~E.
Additional experiments and analyses are provided in Appendix~F.

\begin{table*}[t]
\centering
{
\small %
\setlength{\tabcolsep}{0.9mm}
\begin{tabular}{@{} l *{14}{c} @{}}
\toprule
& \multicolumn{7}{c}{Amazon-M2} & \multicolumn{7}{c}{Industrial Dataset} \\
\cmidrule(lr){2-8} \cmidrule(lr){9-15}
& R@5$\uparrow$ & N@5$\uparrow$ & R@10$\uparrow$ & N@10$\uparrow$ & $\mathcal{L}_{\text{recon}}\downarrow$ & Ent.$\uparrow$ & Util.$\uparrow$ & R@5$\uparrow$ & N@5$\uparrow$ & R@10$\uparrow$ & N@10$\uparrow$ & $\mathcal{L}_{\text{recon}}\downarrow$ & Ent.$\uparrow$ & Util.$\uparrow$  \\ \midrule
RQ-VAE [NIPS'23]       & 4.04 & 2.73 & 7.45 & 3.84 & \ul{0.0008} & \ul{5.48} & \ul{0.98} & 18.06 & 14.29 & 21.44 & 15.35 & \ul{0.0051} & 3.33 & 0.75 \\
+ CoST [RecSys'24]     & 5.87 & 3.99 & 7.79 & 4.62 & \textbf{0.0003} & \textbf{5.52} & \textbf{1.00} & 17.73 & 14.04 & 21.22 & 15.17 & 0.0059 & \textbf{5.59} & \ul{0.99} \\
+ LETTER [CIKM'24]     & 4.65 & 2.76 & 7.55 & 3.66 & \ul{0.0008} & \textbf{5.52} & \textbf{1.00} & 18.04 & \ul{14.44} & 21.47 & 15.55 & 0.0054 & 4.21 & \textbf{1.00} \\
+ COSETTE [CoRR'25]    & 5.60 & 3.60 & 7.72 & 4.29 & 0.0010 & 5.15 & 0.72 & \ul{18.44} & 14.41 & \ul{22.06} & \ul{15.58} & 0.0053 & 3.72 & 0.77 \\
+ CAT-ID$^2$ [WSDM'26] & \ul{6.74} & \ul{4.07} & \textbf{10.15} & \ul{5.17} & \textbf{0.0003} & \textbf{5.52} & \ul{0.98} & 14.84 & 11.89 & 17.50 & 12.74 & 0.0052 & \ul{4.79} & \textbf{1.00} \\
\rowcolor[HTML]{EFEFEF}
+ TopoSID              & \textbf{7.81} & \textbf{5.07} & \ul{9.64} & \textbf{5.68} & \ul{0.0008} & 5.37 & 0.92 & \textbf{18.58} & \textbf{14.65} & \textbf{22.12} & \textbf{15.78} & \textbf{0.0050} & 3.55 & 0.80 \\
\quad \textit{$\Delta$ (\%)} & \textcolor{WinGreen}{+93.3} & \textcolor{WinGreen}{+85.7} & \textcolor{WinGreen}{+29.4} & \textcolor{WinGreen}{+47.9} & \textcolor{IgnoreGray}{0.0} & \textcolor{LoseRed}{-2.0} & \textcolor{LoseRed}{-6.1} & \textcolor{WinGreen}{+2.9} & \textcolor{WinGreen}{+2.5} & \textcolor{WinGreen}{+3.2} & \textcolor{WinGreen}{+2.8} & \textcolor{WinGreen}{-2.0} & \textcolor{WinGreen}{+6.8} & \textcolor{WinGreen}{+6.7} \\
\midrule
OPQ [CoRR'25]          & 4.75 & 2.91 & 7.47 & 3.76 & 0.0006 & 5.37 & \textbf{1.00} & 17.46 & 13.81 & 21.16 & 15.01 & \textbf{0.0029} & 5.52 & \textbf{1.00} \\
\rowcolor[HTML]{EFEFEF}
+ TopoSID              & \textbf{6.57} & \textbf{4.17} & \textbf{9.30} & \textbf{5.06} & \textbf{0.0002} & \textbf{5.38} & \textbf{1.00} & \textbf{17.69} & \textbf{14.01} & \textbf{21.24} & \textbf{15.16} & {0.0031} & \textbf{5.58} & \textbf{1.00} \\
\quad \textit{$\Delta$ (\%)} & \textcolor{WinGreen}{+38.3} & \textcolor{WinGreen}{+43.3} & \textcolor{WinGreen}{+24.5} & \textcolor{WinGreen}{+34.6} & \textcolor{WinGreen}{-66.7} & \textcolor{WinGreen}{+0.2} & \textcolor{IgnoreGray}{0.0} & \textcolor{WinGreen}{+1.3} & \textcolor{WinGreen}{+1.5} & \textcolor{WinGreen}{0.4} & \textcolor{WinGreen}{+1.0} & \textcolor{LoseRed}{+6.9} & \textcolor{WinGreen}{+1.1} & \textcolor{IgnoreGray}{0.0} \\
\midrule
MMQ [WSDM'26]          & 6.91 & 4.72 & 12.03 & 6.32 & \textbf{0.0002} & 5.36 & \textbf{1.00} & 16.68 & 13.69 & 20.23 & 14.81 & 0.0059 & \textbf{4.93} & \textbf{1.00} \\
\rowcolor[HTML]{EFEFEF}
+ TopoSID              & \textbf{12.56} & \textbf{8.61} & \textbf{16.94} & \textbf{10.02} & \textbf{0.0002} & \textbf{5.47} & \textbf{1.00} & \textbf{17.85} & \textbf{14.18} & \textbf{21.44} & \textbf{15.34} & \textbf{0.0056} & {4.63} & \textbf{1.00} \\
\quad \textit{$\Delta$ (\%)} & \textcolor{WinGreen}{+81.8} & \textcolor{WinGreen}{+82.4} & \textcolor{WinGreen}{+40.8} & \textcolor{WinGreen}{+58.5} & \textcolor{IgnoreGray}{0.0} & \textcolor{WinGreen}{+2.1} & \textcolor{IgnoreGray}{0.0} & \textcolor{WinGreen}{+7.0} & \textcolor{WinGreen}{+3.6} & \textcolor{WinGreen}{+6.0} & \textcolor{WinGreen}{+3.6} & \textcolor{WinGreen}{-5.1} & \textcolor{LoseRed}{-6.1} & \textcolor{IgnoreGray}{0.0} \\
\midrule
PSRQ [CIKM'25]         & 10.83 & 8.17 & 15.65 & 9.71 & 0.0006 & 5.37 & \textbf{1.00} & 18.11 & 14.34 & 21.51 & 15.42 & 0.0061 & 4.06 & 0.93 \\
\rowcolor[HTML]{EFEFEF}
+ TopoSID              & \textbf{17.58} & \textbf{14.90} & \textbf{21.33} & \textbf{16.10} & \textbf{0.0002} & \textbf{5.38} & \textbf{1.00} & \textbf{18.65} & \textbf{14.79} & \textbf{22.02} & \textbf{15.88} & \textbf{0.0053} & \textbf{4.18} & \textbf{0.94} \\
\quad \textit{$\Delta$ (\%)} & \textcolor{WinGreen}{+62.3} & \textcolor{WinGreen}{+82.4} & \textcolor{WinGreen}{+36.3} & \textcolor{WinGreen}{+65.8} & \textcolor{WinGreen}{-66.7} & \textcolor{WinGreen}{+0.2} & \textcolor{IgnoreGray}{0.0} & \textcolor{WinGreen}{+3.0} & \textcolor{WinGreen}{+3.1} & \textcolor{WinGreen}{+2.4} & \textcolor{WinGreen}{+3.0} & \textcolor{WinGreen}{-13.1} & \textcolor{WinGreen}{+2.7} & \textcolor{WinGreen}{+1.1} \\
\bottomrule
\end{tabular}%
}
\caption{Performance comparison on the Amazon-M2 and industrial datasets.
R@K and N@K denote \textit{Recall@K} and \textit{NDCG@K}, respectively.
$\mathcal{L}_{\text{recon}}$ is {reconstruction loss}, Ent.\ is {token distribution entropy}, and Util.\ is {codebook utilization}.
The percentage row under each backbone indicates the relative improvement of TopoSID over backbone.
Within each backbone group the best result is {bolded}; the runner-up is {underlined} in the RQ-VAE group, where the five augmentation variants are directly comparable.
{Green} and {red} numbers indicate performance improvement and degradation over backbone, respectively; for $\mathcal{L}_{\text{recon}}$, a negative relative change indicates an improvement.}
\label{tab: performance-comparison}
\end{table*}

\subsection{Offline Experiment Results (RQ1-4)}

\subsubsection{Performance Comparison (RQ1).}
As shown in Table~\ref{tab: performance-comparison}, \ours outperforms RQ-VAE augmentation baselines on most recommendation metrics across both datasets. Specifically,
1) CoST and LETTER improve over RQ-VAE on most metrics on Amazon-M2 but yield marginal gains or even degradation on the industrial dataset, suggesting that optimizing individual item representations without explicit relational supervision offers limited benefits in large-scale recommendation scenarios.
2) COSETTE and CAT-ID$^2$, both employing binary, first-order pairwise supervision, emerge as the strongest baselines on the industrial dataset and Amazon-M2, respectively, highlighting the importance of explicitly modeling inter-item relations. Notably, CAT-ID$^2$ obtains the highest Recall@10 on Amazon-M2 yet substantially underperforms the backbone industrially, suggesting that predefined categories do not always align with user preferences and that forcibly aligning SID hierarchies with category trees can hurt recommendation performance.
3) By jointly modeling continuous, high-order pairwise similarities from interaction and attribute graphs, \ours consistently improves all four backbones across both datasets, achieving the best overall performance with PSRQ. Although pairwise alignment occasionally increases $\mathcal{L}_{\text{recon}}$, the consistent downstream improvements suggest that preserving inter-item topology is more critical than per-item reconstruction accuracy in generative recommendation.

\begin{table*}[t]
\centering
{
\setlength{\tabcolsep}{0.9mm}
\small
\begin{tabular}{l ccccccc ccccccc}
\toprule
 & \multicolumn{7}{c}{Amazon-M2 (Backbone: PSRQ)} & \multicolumn{7}{c}{Industrial Dataset (Backbone: MMQ)} \\
\cmidrule(lr){2-8} \cmidrule(lr){9-15}
Variant & R@5$\uparrow$ & N@5$\uparrow$ & R@10$\uparrow$ & N@10$\uparrow$ & $\mathcal{L}_{\text{recon}} \downarrow$ & Ent.$\uparrow$ & Util.$\uparrow$ & R@5$\uparrow$ & N@5$\uparrow$ & R@10$\uparrow$ & N@10$\uparrow$ & $\mathcal{L}_{\text{recon}} \downarrow$ & Ent.$\uparrow$ & Util.$\uparrow$ \\
\midrule
\rowcolor[HTML]{EFEFEF}
Full & 17.58 & 14.90 & 21.33 & 16.10 & 0.0002 & 5.3788 & 1.00 & 17.85 & 14.18 & 21.44 & 15.34 & 0.0056 & 4.63 & 1.00 \\
\midrule
(1) w/o CF Topology & 17.38 & 15.09 & 20.57 & 16.09 & 0.0002 & 5.3802 & 1.00 & 17.57 & 13.86  & 21.23 &  15.04 & 0.0056 & 4.20 & 1.00 \\
(2) w/o Attr Topology    & 17.02 & 12.84 & 20.64 & 14.02 & 0.0002 & 5.3796 & 1.00 & 17.70 & 14.10 & 21.35 & 15.24 & 0.0059 & 4.13 & 1.00 \\
(3) w/o high-order  & 16.68 & 13.46 & 19.43 & 14.35 & 0.0002 & 5.3788 & 1.00 & 17.61 & 13.93 & 21.37 & 15.14 & 0.0058 & 4.74  & 1.00 \\
\bottomrule
\end{tabular}
}
\caption{Ablation study of TopoSID. The ``Full'' row represents the complete TopoSID framework. We use PSRQ on Amazon-M2 because it achieves the strongest recommendation performance on this dataset, and MMQ on the industrial dataset because it is used in our production system and online A/B test.}
\label{tab: ablation-study}
\end{table*}

\subsubsection{Ablation Study (RQ2).} As shown in Table~\ref{tab: ablation-study}, removing either $\mathcal{L}_{\mathcal{G}_{\text{cf}}}$ (\textit{w/o CF Topology}) or $\mathcal{L}_{\mathcal{G}_{\text{attr}}}$ (\textit{w/o Attr Topology}) reduces most recommendation metrics, confirming that collaborative and attribute-based signals provide complementary relational supervision. Restricting similarity to first-order neighborhoods (\textit{w/o high-order}) shows a substantial drop, particularly on Amazon-M2. This demonstrates that first-order co-occurrence and attribute sharing alone are insufficient, and multi-hop structures are critical for encoding nuanced relational geometry into SIDs.

\begin{figure}[t]
    \centering
    \includegraphics[width=0.9\linewidth]{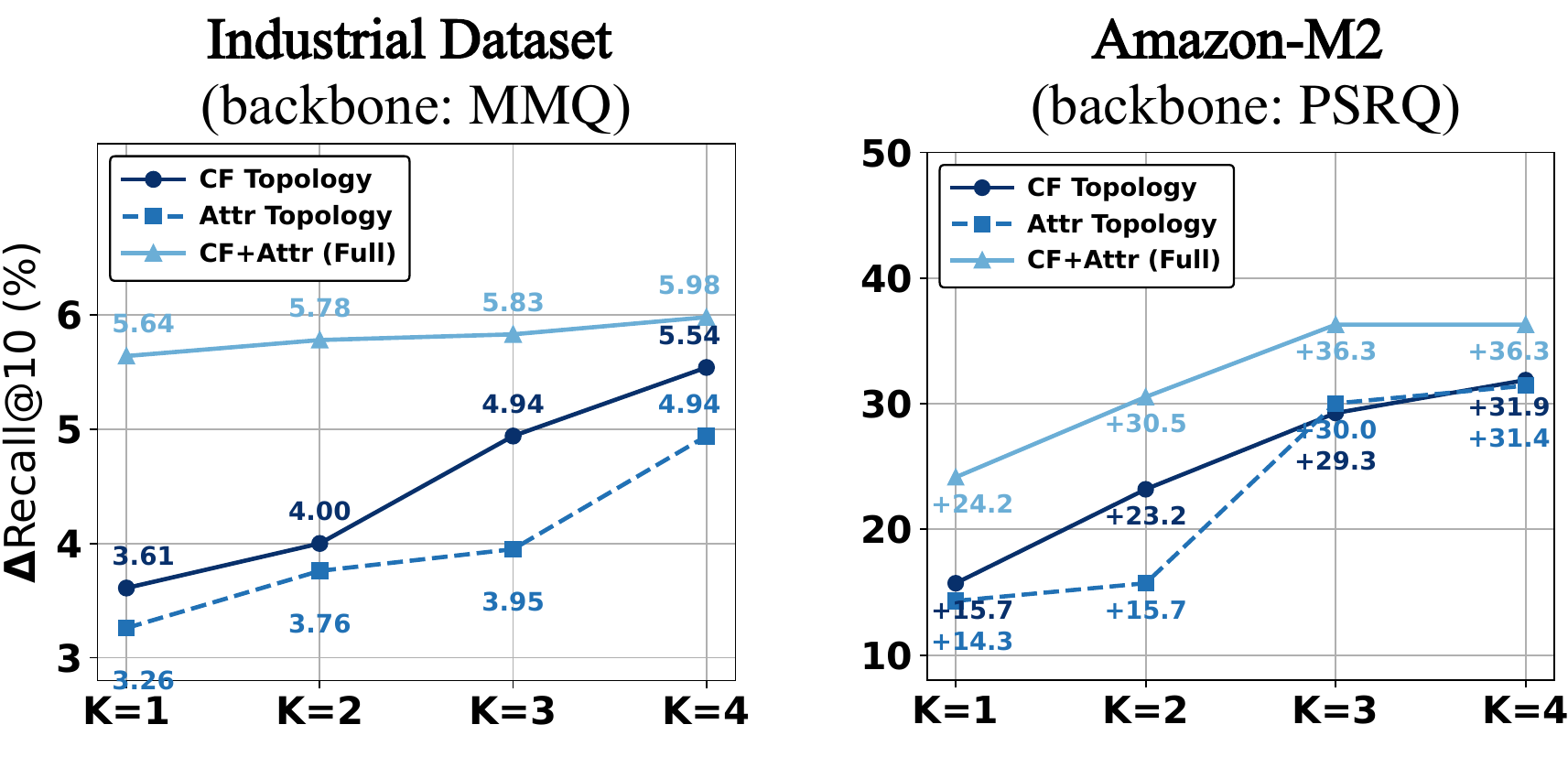}
    \caption{Relative Recall@10 gains (\%) over each backbone by topology order $K$ and information source.}
    \label{fig: order-k}
\end{figure}

\subsubsection{Impact of Topology Order $K$ (RQ3).}
Figure~\ref{fig: order-k} shows performance improvement over the backbone across $K \in [1,4]$. Overall, performance improves as $K$ increases, validating the necessity of high-order signals. The combined model consistently outperforms individual components, confirming they provide complementary information.

\subsubsection{Visualization Analysis (RQ4).}
\begin{figure}[t]
\centering
\includegraphics[width=0.9\linewidth]{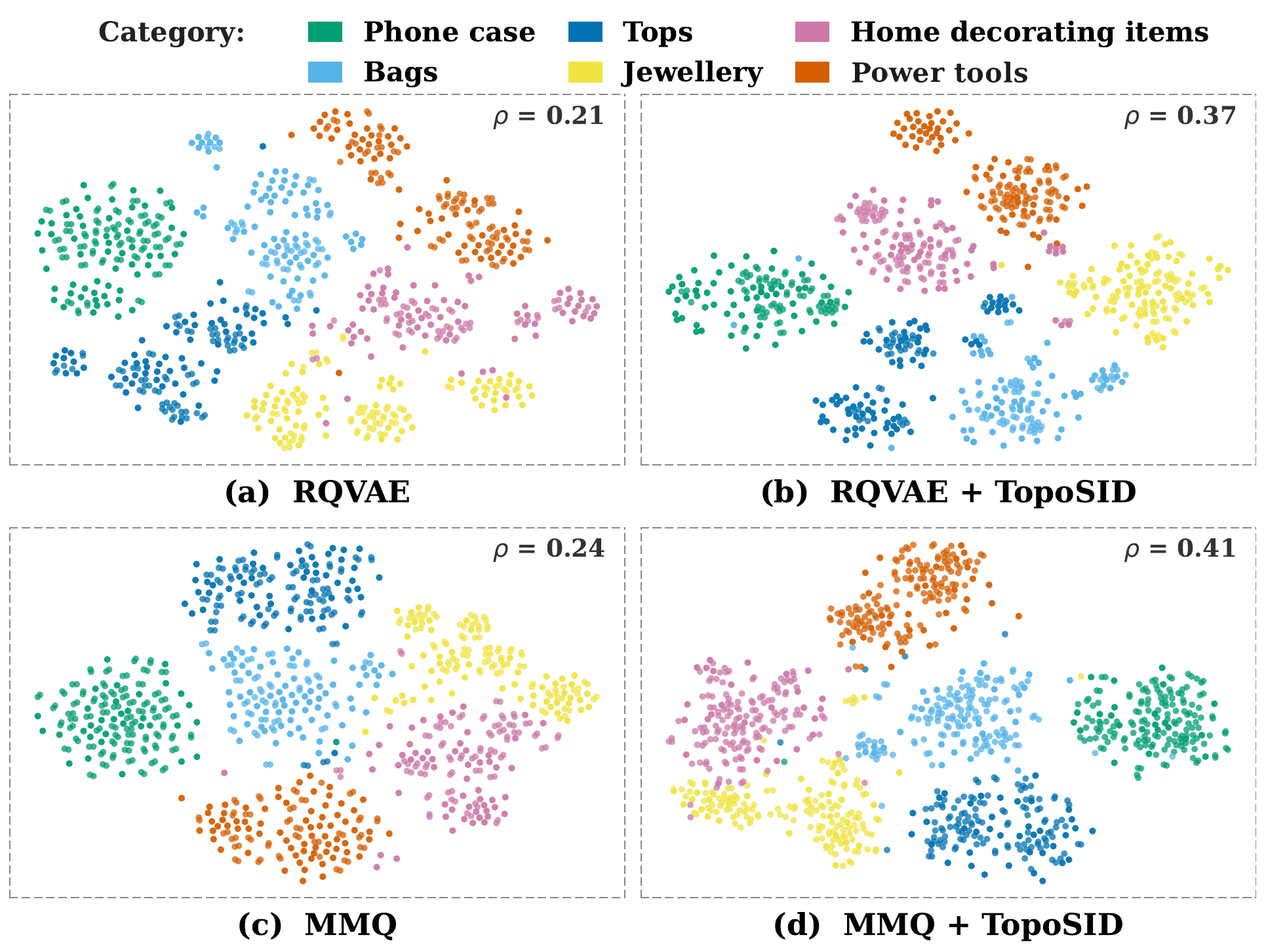}
\caption{T-SNE visualization of SID embeddings on the industrial dataset. Each subplot reports the Spearman correlation ($\rho$) between $S_{\text{SID}}$ and $S_{\mathcal G}$ over sampled item pairs.}
\label{fig:visualization_tsne}
\end{figure}

Figure~\ref{fig:visualization_tsne} visualizes item-level SID embeddings in the industrial dataset via t-SNE~\cite{van2008visualizing}.
The SID embeddings in baseline tokenizers (RQ-VAE, MMQ) exhibit clustering effects but scattered intra-category items and overlapping inter-category boundaries.
In contrast, \ours produces significantly clearer cluster boundaries that highly coincide with ground-truth categories. %
To complement the visualization, we further measure the Spearman correlation between pairwise SID similarity and graph-derived topological similarity over sampled item pairs (see Appendix~E for details). \ours consistently achieves higher correlation, indicating that the learned SID space better preserves the relational topology encoded in the graphs.
\subsection{Online Experiments (RQ5)}
To verify the practical effectiveness of TopoSID, we conducted a 10-day A/B test on a large-scale e-commerce advertising platform from May 4 to May 14, 2026, involving 10\% of live traffic partitioned via orthogonal hashing.

\textbf{Experimental Setting.} The control group utilized the existing production baseline: REG4REC~\cite{xing2025reg4rec} with MMQ-generated SIDs~\cite{xu2025mmq}. The experimental group integrated \ours to refine these SIDs, keeping all other system components identical for a fair comparison.

\textbf{Performance and Analysis.} \ours achieved significant gains across all metrics: advertising revenue (+1.77\%), ROI (+2.90\%), and GMV (+4.64\%), with zero additional inference delay. All improvements are statistically significant ($p < 0.05$), demonstrating \ours's ability to create substantial economic value in real-world production.
\section{Related Work}

This section focuses on item tokenization and relational modeling in SID construction. Broader discussions on LLM-based and graph-based methods are in Appendix~G.

\subsubsection{Item Tokenization in GR.}
Generative recommendation (GR) reframes next-item prediction as an autoregressive sequence generation task~\cite{rajput2023recommender, deng2025onerec}. Under this paradigm, assigning a compact and semantically rich discrete token sequence (Semantic ID) to each item is the fundamental first step. Currently, Vector Quantization, notably RQ-VAE~\cite{lee2022autoregressive}, is the dominant approach. Despite their success in reconstructing individual item features~\cite{jin2023language, si2024generative, pat2026tokenization}, these methods encode items independently, inherently lacking explicit supervision over inter-item relations in the learned SID space.

\subsubsection{Relational Modeling in SID Construction.}
To inject relational semantics into SIDs, recent efforts mainly follow two paradigms:

1)~\textbf{Pointwise Modality Alignment.}
Many methods fuse multi-modal signals before or during quantization~\cite{liu2024mmgrec, li2025bbqrec}. For instance, LETTER~\cite{wang2024learnable} aligns tokenization with pre-trained collaborative embeddings, and MMQ~\cite{xu2025mmq} fuses heterogeneous signals via mixed codebooks. However, these methods compress relational structures into dense embeddings and align them \textit{pointwise}. The pairwise geometry among items is never explicitly modeled during discrete token allocation.

2)~\textbf{Binary First-Order Pairwise Supervision.}
A few recent works introduce explicit pairwise constraints. COSETTE~\cite{lepage2025closing} and SaviorRec~\cite{yao2025saviorrec} utilize item co-occurrence as positive pairs for binary classification, and CAT-ID$^2$~\cite{liu2025cat} employs contrastive learning for items sharing the same category tree. While they impose relational constraints, their supervision signals are binary and strictly first-order. They fail to capture the continuous, multi-hop topological structures that are crucial for comprehensive relevance modeling.

3)~\textbf{Embedding-Space Topology Preservation.}
A concurrent work, TopoTok~\cite{liu2026topology}, also recognizes the importance of structural preservation and introduces hierarchical knowledge distillation to maintain ``topology'' during quantization. However, its definition of ``topology'' is different from ours: It refers to geometric proximity within the semantic embedding manifold, purely to mitigate quantization loss, without introducing any external structural knowledge.

In contrast, \textbf{TopoSID} defines topology from a rigorous graph-theoretic perspective.
It bridges the aforementioned gaps by supervising SID similarities with continuous, high-order topological scores derived from the interaction and attribute graphs. It introduces external structural knowledge entirely absent from pretrained semantic embeddings into the discrete space, achieving nuanced multi-scale relational alignment without introducing trainable graph parameters.
\section{Conclusion and Future Work}

In this paper, we address the lack of inter-item relational supervision in generative recommendation with \ours, which aligns SID similarities with multi-hop topological scores from interaction and attribute graphs to inject collaborative and semantic dependencies into the discrete item space. Experiments across multiple backbones and a large-scale online A/B test show significant performance gains and industrial scalability. Future work may explore temporal alignment, adaptive item-specific aggregation depths, and extensions to user modeling and richer relational sources.

\section*{Acknowledgments}
This work is supported by the National Natural Science Foundation of China (62476244,62372399), the Open Fund of the State Key Laboratory of AI Safety (Grant No. 2026-15), the Fundamental Research Funds for the Central Universities(226-2026-00179), the Open Research Fund of The State Key Laboratory of Blockchain and Data Security Zhejiang University (A2508), and the Zhejiang Provincial Natural Science Foundation of China under Grant No. LHZSD24F020001.
\bibliography{Chen}

\appendix
\setcounter{secnumdepth}{2}
\clearpage
\section{Proof of Lemma 1} \label{sec: app lemma1 proof}

In this section, we prove Lemma 1, demonstrating that the topological similarity $S_{\mathcal G}(x,y)$ is mathematically equivalent to the expected inner product of node features propagated through a virtual multi-layer GCN.

\begin{proof}
First, we formalize the output of a multi-layer GCN with mean-pooling aggregation.
The feature representation of node $x$ at the $k$-th layer is the average of the initial features of all nodes in its $k$-hop multiset neighborhood $\mathcal N_x^{(k)}$. The layer output can be written as:
\begin{equation} \label{eq:hk_def}
\mathbf{h}_x^{(k)} = \sum_{u \in \mathcal N_x^{(k)}}\frac{\mathbf{h}_u^{(0)}}{\left|\mathcal N_x^{(k)}\right|}
\end{equation}
where the summation iterates over all elements in the multiset $\mathcal N_x^{(k)}$, naturally accounting for their repetitions.

Next, we evaluate the expected dot product between the $k$-th layer representations of nodes $x$ and $y$. Using Eq.\eqref{eq:hk_def} and the linearity of expectation, we have:
\begin{align}
&\mathbb{E}\!\left[\left(\mathbf{h}_x^{(k)}\right)^\top \mathbf{h}_y^{(k)}\right] \nonumber \\
& = \mathbb{E}\!\left[ \Big( \sum_{u \in \mathcal N_x^{(k)}} \frac{\mathbf{h}_u^{(0)} }{\left|\mathcal N_x^{(k)}\right|}\Big)^\top \Big( \sum_{v \in \mathcal N_y^{(k)}} \frac{\mathbf{h}_v^{(0)}}{\left|\mathcal N_y^{(k)}\right|} \Big) \right] \\
& = \sum_{u \in \mathcal N_x^{(k)}} \sum_{v \in \mathcal N_y^{(k)}} \frac{\mathbb{E}\!\left[ \left(\mathbf{h}_u^{(0)}\right)^\top \mathbf{h}_v^{(0)} \right]}{\left|\mathcal N_x^{(k)}\right| \left|\mathcal N_y^{(k)}\right|} \label{eq:expectation_expansion}
\end{align}

Since the initial node features $\mathbf{h}^{(0)} \in \mathbb R^{|\mathcal V| \times d_{\mathbf h}}$ are drawn i.i.d. from $\mathcal{N}(\mu, \sigma^2)$, the expectation of the product of two features is:
\begin{align}
    \mathbb{E}\!\left[ \left(\mathbf h_{u}^{(0)}\right)^\top \mathbf h_{v}^{(0)} \right] & =
    \begin{cases}
    d_{\mathbf h}\mu^2 + d_{\mathbf h}\sigma^2 & \text{if } u = v \\
    d_{\mathbf h}\mu^2 & \text{if } u \neq v
    \end{cases} \\
    & = d_{\mathbf h} \mu^2 + d_{\mathbf h} \sigma^2 \mathbb{I}_{\{u=v\}} \label{eq:dot_prod_expectation}
\end{align}
where $\mathbb{I}_{\{u=v\}}$ is the indicator function that equals 1 if $u$ and $v$ refer to the same node, and 0 otherwise.

Substituting Eq.\eqref{eq:dot_prod_expectation} back into Eq.\eqref{eq:expectation_expansion}, we can split the double summation into two parts:
\begin{align}
&\mathbb{E}\!\left[\left(\mathbf{h}_x^{(k)}\right)^\top \mathbf{h}_y^{(k)}\right] \nonumber \\
&= \sum_{u \in \mathcal N_x^{(k)}} \sum_{v \in \mathcal N_y^{(k)}} \frac{ d_{\mathbf h} \mu^2 + d_{\mathbf h} \sigma^2 \mathbb{I}_{\{u=v\}} }{\left|\mathcal N_x^{(k)}\right| \left|\mathcal N_y^{(k)}\right|}  \nonumber \\
&= d_{\mathbf h} \mu^2 + d_{\mathbf h} \sigma^2 \frac{\sum_{u \in \mathcal N_x^{(k)}} \sum_{v \in \mathcal N_y^{(k)}}\mathbb{I}_{\{u=v\}}}{\left|\mathcal N_x^{(k)}\right| \left|\mathcal N_y^{(k)}\right|}
\label{eq:summation_of_E}
\end{align}
By the definition of $f_k(x,y)$ in Eq.\eqref{eq:definition_f}, Eq.\eqref{eq:summation_of_E} simplifies to:
\begin{equation}
\mathbb{E}\!\left[\left(\mathbf{h}_x^{(k)}\right)^\top \mathbf{h}_y^{(k)}\right] = d_{\mathbf h} \mu^2 + d_{\mathbf h} \sigma^2 f_k(x,y)
\end{equation}
By rearranging the above equation, we can express $f_k(x,y)$ in terms of the expected dot product:
\begin{equation}
f_k(x,y) = \frac{1}{d_{\mathbf h} \sigma^2} \mathbb{E}\!\left[\left(\mathbf{h}_x^{(k)}\right)^\top \mathbf{h}_y^{(k)}\right] - \frac{\mu^2}{\sigma^2}
\label{eq:fk_expressed}
\end{equation}

Finally, we substitute Eq.\eqref{eq:fk_expressed} into the definition of the topological similarity $S_{\mathcal G}(x, y)$ in Eq.\eqref{eq:definition_S_G}:
\begin{align}
S_{\mathcal G}(x, y) &= \alpha_0 + \sum_{k=1}^{K} \alpha_k f_k(x, y) \nonumber \\
&= \alpha_0 + \sum_{k=1}^{K} \alpha_k \left( \frac{1}{d_{\mathbf h} \sigma^2} \mathbb{E}\!\left[\left(\mathbf{h}_x^{(k)}\right)^\top \mathbf{h}_y^{(k)}\right] \right. \nonumber \\
&\qquad\left.{} - \frac{\mu^2}{\sigma^2} \right) \nonumber \\
&= \Big( \alpha_0 - \frac{\mu^2}{\sigma^2} \sum_{k=1}^{K} \alpha_k \Big) \nonumber \\
&\qquad{} + \sum_{k=1}^{K} \frac{\alpha_k}{d_{\mathbf h} \sigma^2}  \mathbb{E}\!\left[\left(\mathbf{h}_x^{(k)}\right)^\top \mathbf{h}_y^{(k)}\right]
\end{align}
By matching the coefficients with the target equation in the Lemma, we define the constants as follows:
\begin{align}
\beta_0 &= \alpha_0 - \frac{\mu^2}{\sigma^2} \sum_{k=1}^{K} \alpha_k \\
\beta_k &= \frac{\alpha_k}{d_{\mathbf h} \sigma^2}, \quad \text{for } k = 1, \dots, K
\end{align}
Since $\beta_0, \beta_1, \dots, \beta_K$ are completely determined by $\alpha_0, \alpha_1, \dots, \alpha_K, d_{\mathbf h}, \mu,$ and $\sigma^2$, the proof is concluded.
\end{proof}

\section{Pure-Order Similarity} \label{sec:app pure-order}

Consider two $(k{-}1)$-hop walks from $x$ and $y$ that end at the same node $u$. Extending both walks along the same edge incident to $u$ yields a pair of $k$-hop walks with a common endpoint. Each such pair of shorter walks thus contributes $|\mathcal{N}_u^{(1)}|$ pairs to the numerator of Eq.\eqref{eq:definition_f}. Consequently, lower-order relationships can dominate $f_k(x,y)$, especially when the shared endpoints have high degrees.

To reduce this redundancy, we subtract the endpoint multiplicities shared at order $k{-}1$ before expanding the remaining occurrences. This gives the pure $k$-th order neighborhood multiset $\mathcal{M}_{x,y}^{(k)}$:
\begin{equation}
\mathcal{M}_{x,y}^{(k)} = \begin{cases}
\mathcal{N}_{x}^{(1)} & k = 1 \\
\biguplus_{u \in (\mathcal{N}_{x}^{(k-1)} \setminus \mathcal{N}_{y}^{(k-1)})} \mathcal{N}_{u}^{(1)} & k > 1
\end{cases}
\end{equation}
where $\mathcal{N}_x^{(k-1)} \setminus \mathcal{N}_y^{(k-1)}$ is the multiset difference. We then define the pure-order similarity:
\begin{equation}
\tilde{f}_k(x,y) = \frac{\displaystyle\sum_{u\in\mathcal{M}_{x,y}^{(k)}}\sum_{v\in\mathcal{M}_{y,x}^{(k)}} \mathbb{I}_{\{u=v\}}}{|\mathcal{M}_{x,y}^{(k)}|\,|\mathcal{M}_{y,x}^{(k)}|}.
\end{equation}
As in Eq.\eqref{eq:definition_f}, this ratio gives the fraction of retained walk pairs that share an endpoint.

In our final similarity score, we use
\begin{equation}
\tilde{S}_{\mathcal G}(x, y) = \alpha_0 +\sum_{k=1}^{K} \alpha_k  \tilde{f}_k(x, y)
\end{equation}
The weights $\alpha_k$ control the contribution of each order to the final score.

\section{Detailed Dataset Descriptions}

The specific information about the two offline datasets we used is as follows:

\subsection{Amazon-M2}
Amazon-M2~\cite{jin2023amazon} is a large-scale, multimodal session-based public dataset featuring millions of user sessions and rich product metadata (\eg titles, brands, and descriptions). Its high-density behavior logs and diverse semantic attributes provide a robust benchmark for constructing Semantic IDs (SID) and evaluating generative recommendation frameworks in complex, real-world scenarios. Each item features eight distinct attributes: \textit{locale}, \textit{price level}, \textit{brand}, \textit{color}, \textit{size}, \textit{model}, \textit{material}, and \textit{author}.

\subsection{Industrial Dataset}
We construct the in-house offline dataset from sequential user behaviors and feedback logs collected on Alibaba’s e-commerce advertising platform.
This dataset contains 35.1 million users and 48.1 million advertisements, collected from October 2025 to March 2026. It contains user behavior sequences with an average length of 162, supplemented by rich multimodal item attributes, including images, titles, and descriptions. Its scale and complexity make it an ideal benchmark for evaluating performance in real-world scenarios. Each item features eight distinct attributes: \textit{category}, \textit{brand}, \textit{seller}, \textit{top category}, \textit{price level}, \textit{review level}, \textit{rating level}, and \textit{item gender}.

\section{Detailed Baseline Descriptions} \label{sec:app baseline}

We evaluate our method against two groups of baselines:

\subsection{RQ-VAE Augmentation Methods}
These methods share RQ-VAE as the item tokenizer backbone and introduce additional training objectives to improve the quality or relational structure of the learned SIDs.
\begin{itemize}
\item \textit{CoST}~\cite{zhu2024cost} replaces RQ-VAE's reconstruction loss with a contrastive objective between inputs and reconstructions to capture semantic item relationships without external information.
\item \textit{LETTER}~\cite{wang2024learnable} injects interaction signals into the SID space by aligning RQ-VAE reconstructions with pretrained collaborative embeddings (\eg LightGCN).
\item \textit{COSETTE}~\cite{lepage2025closing} incorporates first-order behavioral signals via a binary classification loss which predicts item co-occurrence in interactions.
\item \textit{CAT-ID$^2$}~\cite{liu2025cat} aligns the attribute category tree with the SID hierarchy via a contrastive loss on items within the same category, capturing first-order item-item grouping signals.
\end{itemize}

\subsection{Item Tokenizer Backbones}
While the preceding discussion focuses on RQ-VAE, we apply TopoSID on several state-of-the-art tokenizer backbones to verify its portability and scalability.
\begin{itemize}
\item \textit{RQ-VAE}~\cite{lee2022autoregressive,rajput2023recommender} is the standard residual-quantized variational autoencoder that assigns hierarchical codes via multi-layer residual quantization.
\item \textit{OPQ}~\cite{ge2013optimized,chen2025onesearch} optimizes product quantization for item tokenization by jointly learning the rotation and parallel codebook assignment.
\item \textit{MMQ}~\cite{xu2025mmq} is a two-stage multimodal tokenizer using multi-expert codebooks with orthogonal regularization, fine-tuned for behavioral alignment to bridge the semantic-behavioral gap.
\item \textit{PSRQ}~\cite{wang2025progressive} mitigates semantic drift in residual quantization by preserving prefix semantic features to generate modality-specific and joint SIDs.
\end{itemize}

\section{Implementation Details}\label{sec:app implement details}

\subsection{Parameter Settings}
\label{sec:app-parameters-1205}
For the Amazon-M2 dataset, we set the codebook capacity to $V=120$, the SID length to $L=3$, and the loss weights are set to $\lambda_{\text{cf}}=\lambda_{\text{attr}}=0.5$; and for the industrial dataset, we use $V=300$, $L=8$, $\lambda_{\text{cf}}=0.6$ and $\lambda_{\text{attr}}=0.4$. The maximum topological order is fixed at $K=4$ and the batch size is set to 512 for both datasets.

For the Amazon-M2 dataset, the topological weights $\{\alpha_k\}_{k=0}^4$ are set to $[0.1, 0.5, 0.2, 0.1, 0.2]$ for graph $\mathcal{G}_{\text{attr}}$ and $\{\alpha_k\}_{k=0}^4=[0.1, 0.1, 0.4, 0.1, 0.4]$ for graph $\mathcal{G}_{\text{cf}}$  , the tolerance margin $\epsilon$ is set to 0.0001, and the learning rate is set to a grid search over $\{0.001, 0.002, 0.005, 0.01, 0.05, 0.1\}$; and for the industrial dataset, we set $\{\alpha_k\}_{k=0}^4=[0.1, 0.4, 0.3, 0.2, 0.1]$ for graph $\mathcal{G}_{\text{attr}}$ and $\{\alpha_k\}_{k=0}^4=[0.1, 0.1, 0.4, 0.1, 0.4]$ for graph $\mathcal{G}_{\text{cf}}$ , $\epsilon=0$, and search learning rate over $\{0.005, 0.01, 0.05, 0.1\}$.

\paragraph{Numerical range of the supervision scores.}
The per-order similarity satisfies $0\leq\tilde f_k\leq1$, $\alpha_0=0.1$, and $\sum_{k=1}^{K}\alpha_k=1$, giving the bound $0.1\leq\tilde S_{\mathcal G}\leq1.1$. Table~\ref{tab:app-score-range-1205} summarizes the empirical score distribution on the two datasets. These observed maxima describe the evaluated scores and do not establish a universal upper bound of one.
\begin{table}[!htbp]
\centering
\begin{tabular}{lcc}
\toprule
Dataset & Mean & Maximum \\
\midrule
Amazon-M2 & 0.1029 & 0.1890 \\
Industrial & 0.1388 & 0.2000 \\
\bottomrule
\end{tabular}
\caption{Empirical graph-supervision score statistics.}
\label{tab:app-score-range-1205}
\end{table}

\subsection{Hardware and Software Environment}
All experiments were conducted on a Linux server running Ubuntu 20.04 and equipped with NVIDIA H20 GPUs (141 GB memory). Our implementation was based on Python 3.6+, TensorFlow 1.15, and NumPy.

\subsection{Representation Learning}
To provide high-quality multi-modal inputs for quantization, we utilize the following pre-trained models to extract item features:
\begin{itemize}
    \item \textit{Collaborative Representations}: Extracted from a SASRec model~\cite{kang2018self} trained on user-item interaction sequences to capture behavioral dependencies.
    \item \textit{Textual Representations}: Derived from the Qwen3-Embedding 7B model~\cite{zhang2025qwen3}, which provides rich semantic embeddings for item titles and descriptions.
    \item \textit{Visual Representations}: Obtained from PailiTAO~\cite{chen2026pailitao}, a state-of-the-art vision-language model pre-trained on large-scale e-commerce advertising data.
\end{itemize}

\subsection{Baseline Reproductions}
We meticulously reproduce all baselines by adhering to the modality configurations specified in their original literature. All methods undergo extensive hyperparameter optimization via grid search, covering learning rates and loss weights (commitment, codebook, and auxiliary).

Specifically, for the Amazon-M2 dataset which lacks granular category metadata, we construct a Category-Price hierarchy (mapping items to price tiers within each category) to support the hierarchical quantization required by CAT-ID$^2$~\cite{liu2025cat}. Notably, to ensure a fair comparison across all frameworks, we evaluate both vanilla MMQ and TopoSID+MMQ using only their Stage-I quantization outputs. By intentionally omitting MMQ's Stage-II downstream fine-tuning, we isolate the incremental gains contributed solely by TopoSID's topological enhancement during the quantization phase. Finally, each baseline is executed multiple times to ensure stability, with the optimal quantizer selected based on intrinsic quantization metrics for subsequent downstream evaluation.

\subsection{Correlation between SID Similarity and Graph Similarity}
To quantify how well the learned SID space preserves graph-derived relational structure, we perform a correlation analysis on the industrial dataset. Specifically, we first uniformly sample a subset of items from the full item catalog, and then form item pairs from the sampled set (with additional uniform pair subsampling when the full pair set is too large). For each sampled pair $(i,j)$, we compute the SID-space similarity $S_{\mathrm{SID}}(i,j)$ using Eq.\eqref{eq: S_SID}, and define the graph-derived similarity using the same combined score as in training:
\[
S_{\mathrm{G}}(i,j)=\lambda_{cf}\,\tilde{S}_{G_{cf}}(i,j)+\lambda_{attr}\,\tilde{S}_{G_{attr}}(i,j).
\]
We then compute the Spearman rank correlation coefficient $\rho$ between $\{S_{\mathrm{SID}}(i,j)\}$ and $\{S_{\mathrm{G}}(i,j)\}$ over all sampled pairs. A higher $\rho$ indicates that the learned SID space more faithfully preserves the relative topological similarity induced by the interaction and attribute graphs.

\subsection{Pair Sampling and Computational Efficiency}
\label{sec:app-efficiency-1205}
The interaction graph and attribute graph are constructed globally from offline user-item logs and item metadata, with preprocessing cost linear in the number of graph edges. During training, however, we neither precompute nor store the full item-item similarity matrix. Instead, topological similarity is computed on demand only for item pairs formed within each mini-batch by querying their local $K$-hop neighborhoods from the global graphs. Therefore, the additional overhead scales with the number of sampled within-batch pairs and their local neighborhood expansion, rather than the full catalog size.

To increase the density of informative training pairs, we organize mini-batches by user id. As a result, items interacted with by the same user are more likely to appear in the same batch, increasing the chance of observing behaviorally related pairs with non-trivial proximity in the interaction graph and often partial overlap in the attribute graph. Compared with uniformly sampling item pairs from the entire vocabulary, this user-local batching strategy substantially reduces the dominance of near-zero-similarity pairs and yields stronger pairwise supervision for similarity alignment.

Importantly, our method does not rely on explicit binary positive/negative labels, nor is alignment restricted to same-user pairs. All item pairs within a mini-batch are eligible for alignment, producing a mixture of highly related, moderately related, and weakly related pairs. This pair distribution is well matched to the margin-based regression objective in Eq.~\eqref{eq:graph-alignment}, which aligns SID similarity with graph-derived topological similarity over a broad range of relation strengths.

\begin{table}[!htbp]
\centering
\begin{tabular}{lc}
\toprule
Training stage & Time \\
\midrule
RQ-VAE tokenizer & 26 min \\
RQ-VAE + TopoSID tokenizer & 100 min \\
Downstream autoregressive model & 6 h \\
\bottomrule
\end{tabular}
\caption{Training times on the industrial dataset.}
\label{tab:app-efficiency-1205}
\end{table}

\paragraph{Complexity and measured training cost.}
Offline graph construction has a complexity of $O(|\mathcal V|+|\mathcal E|)$ and an additional per-step topology-computation cost of $O(B^2T)$, where $B$ is the batch size and $T$ denotes the local $K$-hop neighborhood size. Table~\ref{tab:app-efficiency-1205} presents the training times. Tokenizer training increases from 26 to 100 minutes (approximately $3.85\times$). The graph is used only during offline tokenizer training, so TopoSID introduces no additional graph computation during autoregressive inference.

\subsection{Data Splitting and Evaluation Protocol}
\label{sec:app-protocol-1205}
All methods use a standard leave-one-out split, following generative recommendation works such as TIGER and LETTER. The additional experiments in Appendix~F evaluate Recall, NDCG, recommendation coverage, prefix sharing, and full-SID collisions.
The interaction graph is constructed using training interactions only; validation and test interactions are excluded from graph construction.

\section{Additional Experiments}
\label{sec:app-supp-experiments-1205}
This section evaluates TopoSID on an additional public dataset and analyzes the discrete SID structure on the industrial dataset.

\subsection{Additional Dataset Evaluation}
\label{sec:app-beauty-1205}
\subsubsection{Dataset and Baselines}
\paragraph{Dataset.}
Amazon-Beauty\footnote{\url{https://mcauleylab.ucsd.edu/public_datasets/data/amazon/datasets.html}} is a public recommendation benchmark drawn from the Beauty category of Amazon product reviews. It provides user--item interactions and product metadata, enabling evaluation of sequential recommendation and semantic item tokenization. We use this dataset to examine recommendation accuracy and catalog coverage beyond the Amazon-M2 and industrial datasets.

\paragraph{Baselines.}
We compare three item tokenization methods:
\begin{itemize}
\item \textit{RQ-VAE}~\cite{lee2022autoregressive,rajput2023recommender} learns a discrete item representation through residual vector quantization. Successive codebooks quantize the residual representation, yielding a hierarchical sequence of semantic tokens.
\item \textit{RQ-KMeans} constructs semantic IDs by applying $k$-means successively to residual item representations. Each stage assigns a centroid and passes the remaining residual to the next stage, providing a clustering-based alternative to the learned RQ-VAE tokenizer.
\item \textit{TopoTok}~\cite{liu2026topology} preserves relational structure in the pretrained semantic embedding space through multi-level topology distillation. Its inter-group, intra-group, and inter-item objectives align relational structure at progressively finer granularities throughout the quantization hierarchy.
\end{itemize}
We additionally apply TopoSID to RQ-VAE and RQ-KMeans to assess its compatibility with both tokenization backbones.

\subsubsection{Recommendation Performance on Amazon-Beauty}
To extend the public-dataset evaluation, we evaluate TopoSID with both RQ-VAE and RQ-KMeans on Amazon-Beauty and include TopoTok as an additional comparison. Table~\ref{tab:app-beauty-1205} reports Recall and NDCG at cutoffs 5 and 10. TopoSID improves all four metrics for each backbone in this comparison, with RQ-KMeans + TopoSID achieving the highest values.
\begin{table}[!htbp]
\centering
{
\small
\setlength{\tabcolsep}{4pt}
\begin{tabular}{@{}lcccc@{}}
\toprule
& \multicolumn{4}{c}{Amazon-Beauty} \\
\cmidrule(lr){2-5}
& R@5$\uparrow$ & N@5$\uparrow$ & R@10$\uparrow$ & N@10$\uparrow$ \\
\midrule
RQ-VAE & 3.74 & 2.41 & 5.71 & 3.05 \\
TopoTok & 3.72 & 2.48 & 5.85 & 3.17 \\
\rowcolor[HTML]{EFEFEF}
+ TopoSID & 3.80 & \ul{2.52} & \ul{5.89} & \ul{3.19} \\
\quad $\Delta$ (\%) & \textcolor{WinGreen}{+1.6} & \textcolor{WinGreen}{+4.4} & \textcolor{WinGreen}{+3.2} & \textcolor{WinGreen}{+4.6} \\
\midrule
RQ-KMeans & \ul{3.81} & 2.43 & 5.86 & 3.08 \\
\rowcolor[HTML]{EFEFEF}
+ TopoSID & \textbf{4.12} & \textbf{2.68} & \textbf{6.27} & \textbf{3.36} \\
\quad $\Delta$ (\%) & \textcolor{WinGreen}{+8.0} & \textcolor{WinGreen}{+10.0} & \textcolor{WinGreen}{+6.9} & \textcolor{WinGreen}{+9.0} \\
\bottomrule
\end{tabular}
}
\caption{Recommendation results on Amazon-Beauty.}
\label{tab:app-beauty-1205}
\end{table}

\subsubsection{Recommendation Coverage across Popularity Groups}
We additionally examine the catalog coverage of the union of all users' Top-10 recommended items on Amazon-Beauty. We define popular and unpopular items as the top and bottom 20\% of items by frequency, respectively. Table~\ref{tab:app-coverage-1205} presents the overall and group-specific coverage. TopoSID slightly increases coverage in both popularity groups. These measurements alone do not establish cold-start robustness or the absence of popularity or user-activity bias.
\begin{table}[!htbp]
\centering
\begin{tabular}{lccc}
\toprule
Method & Overall & Popular & Unpopular \\
\midrule
RQ-VAE & 15.61 & 49.74 & 2.99 \\
RQ-VAE + TopoSID & 15.95 & 50.01 & 3.10 \\
\bottomrule
\end{tabular}
\caption{Top-10 recommendation coverage (\%) on Amazon-Beauty.}
\label{tab:app-coverage-1205}
\end{table}

\subsection{Codebook Analysis on the Industrial Dataset}
\label{sec:app-codebook-1205}
We analyze the discrete SID structure of MMQ and MMQ + TopoSID on the industrial dataset, complementing the corresponding main-table results. We use item pairs within the same category to represent related items. For two distinct items sampled within a category, the length-$k$ prefix-sharing probability is the probability that their first $k$ SID tokens are identical. Table~\ref{tab:app-prefix-1205} presents these probabilities for prefix lengths one through eight.
\begin{table}[!htbp]
\centering
\begin{tabular}{ccc}
\toprule
Prefix length & MMQ & MMQ + TopoSID \\
\midrule
1 & 3.4683 & 4.7564 \\
2 & 1.3400 & 0.8906 \\
3 & 0.3752 & 0.0868 \\
4 & 0.0339 & 0.0176 \\
5 & 0.0054 & 0.0074 \\
6 & 0.0016 & 0.0028 \\
7 & 0.0005 & 0.0009 \\
8 & 0.0005 & 0.0006 \\
\bottomrule
\end{tabular}
\caption{Intra-category prefix-sharing probabilities (\%) on the industrial dataset.}
\label{tab:app-prefix-1205}
\end{table}

TopoSID increases sharing at the first token and decreases it at lengths two through four, consistent with coarser initial grouping and finer separation at intermediate prefixes. Sharing increases at lengths five through eight, so the changes are not monotonic across SID positions. The overall full-SID collision rate decreases from 1.55\% to 1.52\%. This catalog-level collision statistic is distinct from the intra-category pair-sharing probability at length eight.
\begin{table}[!htbp]
\centering
\begin{tabular}{lc}
\toprule
Method & Full-SID collision rate (\%) \\
\midrule
MMQ & 1.55 \\
MMQ + TopoSID & 1.52 \\
\bottomrule
\end{tabular}
\caption{Overall full-SID collision rates on the industrial dataset, reported separately from pairwise prefix sharing.}
\label{tab:app-collision-1205}
\end{table}

\section{Extended Related Work}\label{sec: app related work}
\subsection{LLM-as-Recommender}
A representative line of work in generative recommendation directly prompts or fine-tunes large language models to generate recommendations from textual item descriptions~\cite{geng2022recommendation, bao2023bi, ji2024genrec, wang2026trustworthy, wang2025msl, yang2026bear, wang2025llm4dsr, cui2026spectran, chen2026bayesianlistwise}. While these methods can leverage rich semantic knowledge, they heavily depend on textual representations and often struggle to efficiently ground generated outputs to massive industrial catalog items, which motivates the SID-based paradigm~\cite{zhu2024cost, xu2026trie} focused on in our main text.

\subsection{Graph-Based Recommendation}
Graph neural networks have been widely used in traditional ID-based recommendation to model high-order user--item relations~\cite{wang2019neural, he2020lightgcn}. Existing methods incorporate graph structure through neighborhood aggregation in graph neural architectures~\cite{chen2024sigformer, chen2025rankformer, chen2026topkgat}, or through interaction-driven training objectives and regularization~\cite{yang2024psl, zhang2025renyiloss, yang2025slk, zhang2026talos, wang2024drgnn}. These approaches show how graph structure and interaction-derived signals can support recommendation. Inspired by this, TopoSID derives multi-order topological similarity scores from graph walk statistics and uses them as pairwise alignment targets. Importantly, unlike traditional GCNs, our method operates without introducing additional trainable graph parameters during tokenization, maintaining strict scalability for large industrial catalogs.

\end{document}